\documentclass[prl,aps,groupaddress,twocolumn,superscriptaddress]{revtex4}
\usepackage{eurosym}
\usepackage{amsfonts}
\usepackage{epsfig,amsmath,graphicx,amssymb,overpic}
\usepackage{bm}
\usepackage{subfigure, xcolor}
\usepackage{float}
\usepackage{multirow}
\usepackage{graphicx}
\usepackage{bm}
\usepackage{mathtools}
\usepackage{microtype}
\usepackage{xcolor}
\usepackage{hyperref}
\usepackage{xcolor}

\hypersetup{colorlinks=true,linkcolor=blue,citecolor=blue,urlcolor=blue}

\begin{document}

\title{Mirror-Protected Dirac Criticality Driven by  Higher-Order Fractional Dispersion}
\author{Li Wang}
\affiliation{{\footnotesize Beijing Institute of Mathematical Sciences and Applications,
Beijing, 101408, China}}
\affiliation{{\footnotesize Yau Mathematical Sciences Center and Department of
Mathematics, Tsinghua University, Beijing, 100084, China}}
\author{Boris A. Malomed}
\affiliation{{\footnotesize Department of Physical Electronics, School of Electrical
Engineering, Faculty of Engineering, and Center for Light-Matter
Interaction, Tel Aviv University, Tel Aviv 69978, Israel}}
\affiliation{{\footnotesize Instituto de Alta Investigaci\'on, Universidad de Tarapac\'a,
Casilla 7D, Arica, Chile}}
\author{Yi Zhu}
\affiliation{{\footnotesize Yau Mathematical Sciences Center and Department of
Mathematics, Tsinghua University, Beijing, 100084, China}}
\affiliation{{\footnotesize Beijing Institute of Mathematical Sciences and Applications,
Beijing, 101408, China}}
\author{Zhenya Yan}
\email{zyyan@mmrc.iss.ac.cn (Corr. author)}
\affiliation{{\footnotesize School of Mathematics and Information Science, Zhongyuan
University of Technology, Zhengzhou 450007, China}}
\affiliation{{\footnotesize Academy of Mathematics and Systems Science, Chinese Academy
of Sciences, Beijing 100190, China}}
\affiliation{{\footnotesize School of Mathematical Sciences, University of Chinese
Academy of Sciences, Beijing 100049, China}}

\begin{abstract}
Dirac criticality is commonly associated with the motion and merger of Dirac
nodes (DNs). We show that, instead, a mirror-protected DN in the
two-dimensional (2D) system with an anisotropic lattice potential may be
driven into a topological critical state, governed by higher-order
fractional dispersion, as its transverse velocity vanishes, while the
central crossing remains intact for a fixed lattice geometry. The resulting
dispersion is linear--quadratic along the coordinate axes and exhibits an
additional curved soft cubic channel. The critical DN remains topologically
nontrivial, and the associated local unfolding redistributes the nodal
winding, while conserving the total winding of the cluster. Thus, the vanishing of the
anisotropic velocity  may provide a route to the Dirac criticality
without annihilation of the protected central node.
\end{abstract}

\maketitle

\textit{Introduction.---} Conventional Dirac nodes (DNs), also called Dirac points, exhibit linear low-energy dispersion and often carry a nontrivial Berry phase \cite%
{CastroNeto2009,Mei2012,Tarruell2012,Jacqmin2014,Ozawa2019,Li2020,Zak1989}.
A familiar departure is the semi-Dirac criticality, with linear and
quadratic dispersions along orthogonal directions \cite%
{Dietl2008,PardoPickett2009,Banerjee2009,Montambaux2009,Delplace2010,Real2020}%
. Topologically nontrivial type-II semi-Dirac points can mediate transitions
between configurations with one and three DNs \cite{Huang2015}.
Besides nodal merging \cite{Montambaux2009,Tarruell2012,Real2020}, periodic
potentials enable anisotropic renormalization  of the Dirac velocity (DV)
\cite{Park2008Anisotropic} and additional zero-energy nodes \cite{BreyFertig2009}%
. Symmetry also constrains velocity vanishing in magic-angle and
band-flattening systems \cite{Chou2020,Sheffer2023}.

In fractional Schr\"odinger models, the L\'evy index (LI)
controls the momentum dependence of the kinetic energy
\cite{Laskin1,Laskin2002,Laskin-book}. Dirac
points occur in continuum honeycomb potentials \cite{FeffermanWeinstein2012}
and their fractional extensions \cite{XieZhu2021}, while varying the fractional order reshapes
Bloch bands in one-dimensional fractional media
\cite{Guyette2026}. Longhi proposed an optical realization
of the fractional Schr\"odinger equation \cite{Longhi2015}.
Optical pulse experiments subsequently used pulse shaping
to program fractional dispersion and emulate linear
\cite{Shilong} and nonlinear \cite{Liu2025Emulator}
fractional Schr\"odinger dynamics.

Here we study how a mirror-protected node reaches criticality
in a fractional continuum model with fixed lattice geometry.
At fixed fractional order, we tune the lattice anisotropy
until the transverse Dirac velocity vanishes while the
longitudinal velocity remains nonzero and the central
crossing persists. Continuing this solution in the fractional
order defines a critical line in parameter space. At a
representative point, the direct band splitting is linear
along the longitudinal axis, quadratic along the transverse
axis, and cubic along a curved minimum-gap trajectory. Unlike symmetry-enforced higher-order Dirac structures in three
dimensions \cite{Wu2020}, this critical structure arises within the same
mirror-protected nodal branch. 
For a sufficiently small loop $\mathcal C$ enclosing only
the representative critical node, the winding satisfies $|\nu_{\mathcal C}|=1$ and the Berry phase is $\gamma_{\mathcal C}=\pi\pmod{2\pi}$ [see Eqs.~(\ref{eq_winding}), (\ref{eq_critical_winding}), and (\ref{eq_critical_berry})].
As $\lambda$ increases through $\lambda_c$, the central
node reverses its winding and two symmetry-related
satellite nodes appear. The total winding of the local
cluster is conserved, as in the nodal reconstructions
studied in bilayer graphene \cite{deGail2012,Mohan2021}.

\textit{The fractional Schr\"odinger model and mirror protection.---}We consider the 2D
fractional Hamiltonian with a spatially periodic potential \cite%
{Laskin2002,Laskin-book,Chaos-review,volume},
\begin{equation}
H_{\alpha }=D_{\alpha }(-\nabla ^{2})^{\alpha /2}+V(\boldsymbol{r}),
\label{eq_full_hamiltonian}
\end{equation}%
where $D_{\alpha }$ is the kinetic prefactor and $(-\nabla^2)^{\alpha/2}$
is the fractional Laplacian of order $\alpha$.  While most works addressed fractional models with LI taking values $%
1<\alpha \leq 2$, higher-order fractional Laplacians also describe
superquadratic kinetic energy \cite{Abatangelo2021}.
Related settings include higher-order diffraction in
photonic crystals \cite{Staliunas}, subdiffractive dynamics
in Bose--Einstein condensates \cite{Staliunas 2}, and
higher-order chromatic dispersion in optics
\cite{de Sterke,de Sterke 2,de Sterke 3,review}.
Here we extend the fractional order to $\alpha>2$.
The potential with period $2\pi /G$, anisotropy $%
\lambda $ (the ratio of the strengths of its $y$ and $x$ components) and
depth $V_{0}$ is
\begin{equation}
V(\boldsymbol{r})=V_{0}\left[ \cos (Gx)+\lambda \cos (Gy)\right] ^{2}.
\label{eq_potential}
\end{equation}%
In the normalized formulation used below, we fix
$D_\alpha=0.5$, $G=2$, and $V_0=20$ throughout
the numerical calculations. Varying the fractional
order $\alpha$ changes the kinetic dispersion
\cite{Laskin1,Laskin2002,Laskin-book,Chaos-review,volume},
while varying $\lambda$ controls the anisotropy
of the lattice potential in Eq.~(\ref{eq_potential}).
For the Bloch quasimomentum $\boldsymbol{k}=(k_{x},k_{y})$, the
cell-periodic Hamiltonian, corresponding to definitions (\ref%
{eq_full_hamiltonian}) and (\ref{eq_potential}), is
\begin{equation}
H_{\alpha }(\boldsymbol{k})=D_{\alpha }\left[ (-i\nabla +\boldsymbol{k})^{2}%
\right] ^{\alpha /2}+V(\boldsymbol{r}).  \label{eq_bloch_hamiltonian}
\end{equation}%
The fractional power is defined spectrally \cite{Riesz}.
On a plane wave indexed by a reciprocal-lattice vector
$\boldsymbol g$, the kinetic term acts by multiplication by
$D_\alpha|\boldsymbol k+\boldsymbol g|^\alpha$.
Over the parameter range studied, varying $\alpha$ and
$\lambda$ preserves the translation group, the Bravais
lattice, and the Brillouin zone.

The Hamiltonian is symmetric under the reflection $\mathcal{M}%
_{x}:(x,y)\mapsto (-x,y)$, \textit{viz}.,
\begin{equation}
\mathcal{M}_{x}H_{\alpha }(k_{x},k_{y})\mathcal{M}_{x}^{-1}=H_{\alpha
}(-k_{x},k_{y}).  \label{eq_mirror_constraint}
\end{equation}%
Hence, on the mirror-invariant line ($k_{x}=0$), $H_{\alpha }(0,k_{y})$
commutes with $\mathcal{M}_{x}$, and its Bloch states can be chosen with
definite mirror eigenvalues,
\begin{equation}
\mathcal{M}_{x}|u_{\pm }\rangle =\pm |u_{\pm }\rangle .
\label{eq_mirror_eigenstates}
\end{equation}%
On the mirror-invariant line, states with opposite mirror eigenvalues cannot hybridize. Their intersection therefore remains a crossing as long as mirror symmetry is preserved
and the two branches continue to intersect.

Dirac velocities characterize the directional linear
dispersion near a node. Their control underlies proposals
for electron-beam collimation in graphene superlattices
\cite{Park2008Collimation} and plays a central role in
band flattening in twisted bilayer graphene
\cite{Bistritzer2011}. Symmetry constrains whether these
velocities can be tuned to zero \cite{Sheffer2023}.
In the present model, mirror symmetry protects the
crossing but does not require a nonzero transverse
Dirac velocity.   At a protected crossing, $%
\boldsymbol{k}_{\mathrm{D}}=(0,k_{\mathrm{D}})$, we define the local
momentum
\begin{equation}
\boldsymbol{p}=\boldsymbol{k}-\boldsymbol{k}_{\mathrm{D}}=(p_{x},p_{y}).
\label{eq_local_momentum_main}
\end{equation}%
At the DN, the two states with opposite mirror-symmetry eigenvalues span a
local degenerate two-band subspace. In the mirror basis, $U_{\mathrm{D}%
}=(|u_{+}\rangle ,|u_{-}\rangle )$, for which $U_{\mathrm{D}}^{\dag }%
\mathcal{M}_{x}U_{\mathrm{D}}=\sigma _{z}$, where $\sigma _{z}$ is the Pauli
matrix, the effective Hamiltonian satisfies relations
\begin{equation}
\sigma _{z}H_{\mathrm{eff}}(p_{x},p_{y})\sigma _{z}=H_{\mathrm{eff}%
}(-p_{x},p_{y}).  \label{eq_local_mirror_constraint}
\end{equation}%
Writing
\begin{equation}
H_{\mathrm{eff}}=d_{0}\mathbb{I}_{2}+\sum_{s=x,y,z}d_{s}\sigma _{s},
\label{eq_effective_pauli_decomposition}
\end{equation}%
where $\mathbb{I}_{2}$ is the unit matrix, and $\sigma _{x,y}$ are the other
Pauli matrices, the mirror constraint yields relations
\begin{align}
d_{0,z}(-p_{x},p_{y})& =d_{0,z}(p_{x},p_{y}),  \notag \\
d_{x,y}(-p_{x},p_{y})& =-d_{x,y}(p_{x},p_{y}).
\label{eq_mirror_parity_constraints}
\end{align}%
For the present scalar model, the plane-wave Bloch
Hamiltonian is real symmetric. Hence the local two-band Hamiltonian is real in a real
mirror frame, and $d_y=0$. Mirror symmetry permits the term
$v_xp_x\sigma_x$, which is linear in the transverse
momentum displacement $p_x$ from the node, but does
not require its coefficient $v_x$ to be nonzero.
The mirror-protected crossing can therefore persist
when the transverse Dirac velocity vanishes.

\textit{Critical line for vanishing transverse Dirac velocity.---}%
The above symmetry analysis shows that the mirror protection is compatible
with the vanishing transverse Dirac velocity. We now aim to find out if this
possibility is actually realized in the microscopic continuum model, while
the protected crossing remains gapless.

For each pair $(\alpha ,\lambda )$ of the control parameters, the nodal
momentum is first recentered with respect to the actual crossing between the
two sectors with opposite signs of the mirror eigenvalues, $\mathcal{M}%
_{x}=\pm 1$. To this end, we define
\begin{equation}
F(\alpha ,\lambda ,k_{\mathrm{D}})=E_{+}(0,k_{\mathrm{D}})-E_{-}(0,k_{%
\mathrm{D}}),  \label{eq_nodal_function}
\end{equation}%
where $E_{\pm }$ denote the energy-band branches continuously tracked as the
control parameters vary within the $\mathcal{M}_{x}=\pm 1$ sectors,
respectively. Then, the corrected nodal momentum is a continuously tracked
root of
\begin{equation}
F(\alpha ,\lambda ,k_{\mathrm{D}})=0.  \label{eq_nodal_condition}
\end{equation}%
All velocity diagnostics below are performed at the resulting node $%
\boldsymbol{k}_{\mathrm{D}}=(0,k_{\mathrm{D}})$.

To track the orientation of the transverse Dirac cone, we use a continuously
oriented real mirror frame and define the signed transverse coefficient
\begin{equation}
v_{x}^{\mathrm{signed}}=\mathrm{Re}\left\langle u_{+}\left\vert \frac{%
\partial H_{\alpha }(\boldsymbol{k})}{\partial k_{x}}\right\vert
u_{-}\right\rangle \bigg|_{\boldsymbol{k}=\boldsymbol{k}_{\mathrm{D}}}.
\label{eq_signed_velocity}
\end{equation}%
In the local two-band Hamiltonian
(\ref{eq_effective_pauli_decomposition}),
$v_x^{\mathrm{signed}}$ is the coefficient of $p_x\sigma_x$.
Its sign depends on the orientation of the real mirror frame.
Along the critical line, we fix the sign in each mirror sector
by requiring positive overlap with the state in the same
sector at the preceding parameter point.

The point at which the transverse velocity vanishes is determined by the
simultaneous conditions (\ref{eq_nodal_condition}) and
\begin{equation}
v_{x}^{\mathrm{signed}}(\alpha ,\lambda ,k_{\mathrm{D}})=0.
\label{eq_signed_critical_condition}
\end{equation}%
The first condition locates the actual symmetry-protected node, while the
second one ensures that its signed transverse velocity vanishes. We verify
that the transverse velocity vanishes by projecting the momentum derivative
of the Hamiltonian onto the degenerate nodal subspace. In terms of the
mirror frame, $U_{\mathrm{D}}=(|u_{+}\rangle ,|u_{-}\rangle )$, we define
\begin{equation}
V_{i}^{(\mathrm{D})}=U_{\mathrm{D}}^{\dagger }\left. \frac{\partial
H_{\alpha }(\boldsymbol{k})}{\partial k_{i}}\right\vert _{\boldsymbol{k}=%
\boldsymbol{k}_{\mathrm{D}}}U_{\mathrm{D}},\qquad i=x,y.
\label{eq_projected_velocity}
\end{equation}%
To remove the common linear tilt, we define
\begin{equation}
\widetilde{V}_{i}^{(\mathrm{D})}=V_{i}^{(\mathrm{D})}-\frac{1}{2}\mathrm{Tr}%
V_{i}^{(\mathrm{D})}\mathbb{I}_{2},  \label{eq_traceless_projected_velocity}
\end{equation}%
where the unit matrix $\mathbb{I}_{2}$ acts on the degenerate nodal
subspace. We define the relative velocity,
\begin{equation}
v_{i}^{\mathrm{phys}}=\left[ \frac{1}{2}\mathrm{Tr}\left( [\widetilde{V}%
_{i}^{(\mathrm{D})}]^{2}\right) \right] ^{1/2},  \label{eq_physical_velocity}
\end{equation}%
which is invariant with respect to unitary basis rotations in the degenerate
subspace. For transverse momentum variations, mirror symmetry
makes $V_x^{(\mathrm D)}$ off-diagonal in the mirror
basis.   We denote the real off-diagonal matrix element in the
	chosen mirror basis by $v_x^{\mathrm{signed}}$. 
In this basis,
$V_x^{(\mathrm D)}=v_x^{\mathrm{signed}}\sigma_x$,
and hence
\begin{equation}
	v_x^{\mathrm{phys}}
	=
	\left|v_x^{\mathrm{signed}}\right|.
	\label{eq_signed_physical_relation}
\end{equation}%
Thus $v_{x}^{\mathrm{phys}}=0$ confirms that the transverse first-order
relative nodal splitting vanishes genuinely, rather than because of a
particular choice of the basis.

Within the lattice-parameter range explored, we found no
mirror-protected node with vanishing transverse DV at any
sampled value of $\alpha$ in $0<\alpha<2.6$.
We traced a critical branch over $2.6\leq\alpha\leq 3.1$
and chose the point at $\alpha=2.70$ as a representative
example. 

We diagonalize the full Bloch Hamiltonian in the plane-wave basis, recenter the node at each trial parameter value by solving the nodal condition Eq.~(\ref{eq_nodal_condition}), and then evaluate the projected velocities. 
At $\alpha=2.70$, we find the representative critical point
at $\lambda_c\simeq0.6500446276$ and
$k_{\mathrm D}\simeq1.1331014062$.
The dispersion and topology calculations at this critical
point use the same numerically refined root. The residual nodal splitting remains at the numerical-resolution limit, while $v_{x}^{%
\mathrm{phys}}$ vanishes within the numerical accuracy and $v_{y}^{\mathrm{%
phys}}\simeq 17.71$ remains finite. Thus, the transverse linear splitting
vanishes without opening a gap or flattening the longitudinal direction.

We recomputed the critical point independently at plane-wave
cutoffs $N=9,11,13,15$. Relative to the $N=15$ result, the
largest changes in $\lambda_c$ and $k_{\mathrm D}$ were
$3.58\times10^{-13}$ and $7.02\times10^{-14}$, respectively.
Across these cutoffs, the residual nodal splitting was at most
$1.20\times10^{-12}$, and the transverse velocity
$v_x^{\mathrm{phys}}$ was at most $1.45\times10^{-13}$.

\begin{figure}[t]
\centering
\includegraphics[width=\columnwidth]
	{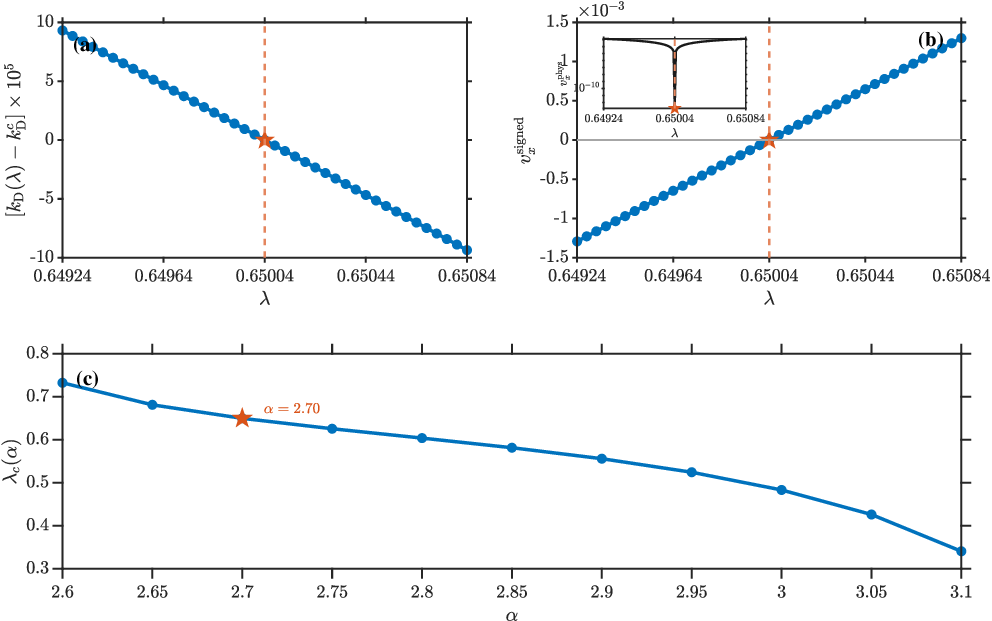}
\caption{\textbf{Critical vanishing of the transverse velocity in the full
continuum model.} (a) The corrected nodal displacement $k_{\mathrm{D}}(%
\protect\lambda )-k_{\mathrm{D}}^{c}$ along the continuously tracked central
mirror-protected branch; the star marks the critical point at fractional order $%
\protect\alpha =2.70$. (b) The signed transverse coefficient $v_{x}^{\mathrm{%
signed}}$ in a vicinity of the critical point. It changes the sign at $%
\protect\lambda =\protect\lambda _{c}$; the inset shows that the
independently evaluated basis-invariant magnitude $v_{x}^{\mathrm{phys}}$
vanishes at the same point. (c) The continuation of the simultaneous nodal
and signed-velocity roots defines the critical line $\protect\lambda _{c}(%
\protect\alpha )$, with the star marking the representative point used in
the local analysis. }
\label{eq_vanish}
\end{figure}

Figure~\ref{eq_vanish} tests the mechanism underlying the vanishing of the
transverse velocity at a representative critical point and along the
corresponding critical-point branch. Panel~(a) shows that the nodal momentum
$k_{\mathrm{D}}$ varies smoothly as the anisotropy parameter $\lambda$
passes through the critical value $\lambda_c$, at which the transverse
velocity vanishes, consistent with continued tracking of the central
mirror-protected nodal branch. Panel~(b) displays the signed transverse
velocity $v_{x}^{\mathrm{signed}}$ in a vicinity of the critical point. It
changes the sign at $\lambda =\lambda _{c}$, while the inset independently
shows the basis-invariant magnitude $v_{x}^{\mathrm{phys}}$ [see Eq. (\ref%
{eq_signed_physical_relation})] vanishing at the same point.

We next vary $\alpha$ and solve the nodal and signed-velocity
conditions at each fractional order to trace the critical line
$\lambda_c(\alpha)$ in Fig.~\ref{eq_vanish}(c).
The lattice periodicity and mirror symmetry are preserved
throughout this continuation, and the central node persists.
Along this branch, we obtained $\lambda_c\simeq0.73$ at
$\alpha=2.6$ and $\lambda_c\simeq0.34$ at $\alpha=3.1$.
The squared smallest singular value of the overlap matrix
between neighboring nodal subspaces had a minimum of about
$0.98$, supporting continuous tracking of the same pair of
bands. At all sampled points on the branch, the residual
nodal splitting was at most about $1.0\times10^{-11}$,
and $v_x^{\mathrm{phys}}\lesssim1.4\times10^{-12}$. The longitudinal velocity $v_y^{\mathrm{phys}}$ remained nonzero at every sampled point on the critical line.

On the critical line, the linear transverse splitting vanishes, while the longitudinal splitting remains linear. We now examine the higher-order terms that govern the
splitting near the representative critical node.



\textit{The higher-order critical dispersion.---} At the critical point, the
signed transverse linear coefficient vanishes, while the longitudinal
velocity remains finite and nonzero. Using the real local two-band frame
introduced above, and denoting the leading higher-order expansion
coefficients by $A$, $B$, and $C$, the traceless part of the critical
Hamiltonian, relevant to the relative band splitting, takes the form of
\begin{equation}
H_{c}(\boldsymbol{p})={}\left( Ap_{x}p_{y}+Cp_{x}^{3}\right) \sigma
_{x}+\left( v_{y}p_{y}+Bp_{x}^{2}\right) \sigma _{z}+\cdots .
\label{eq_criticalH}      
\end{equation}%
In the chosen mirror basis, the traceless longitudinal
velocity matrix is $\widetilde V_y^{(\mathrm D)}=v_y\sigma_z$,
so that $v_y^{\mathrm{phys}}=|v_y|$.
Here $Bp_{x}^{2}$ is the leading transverse contribution to the diagonal
component, whereas $Ap_{x}p_{y}$ and $Cp_{x}^{3}$ are the leading
higher-order off-diagonal terms, once the linear term $v_{x}p_{x}$ vanishes.
The corresponding local band splitting is
\begin{equation}
\Delta (\boldsymbol{p})=2\sqrt{d_{x}^{2}(\boldsymbol{p})+d_{z}^{2}(%
\boldsymbol{p})}.  \label{eq_critical_splitting}
\end{equation}

The coordinate-axis scaling follows immediately from Eq.~(\ref{eq_criticalH}%
). Along the longitudinal direction, $p_{x}=0$, Eq. (\ref%
{eq_critical_splitting}) yields
\begin{equation}
\Delta (0,p_{y})=2|v_{y}||p_{y}|+O(p_{y}^{2}),  \label{eq_linear_axis}
\end{equation}%
whereas along the transverse direction, $p_{y}=0$, one has
\begin{equation}
\Delta (p_{x},0)=2|B||p_{x}|^{2}+O(|p_{x}|^{4}).  \label{eq_quadratic_axis}
\end{equation}%
The coordinate axes therefore display semi-Dirac-type linear--quadratic
critical scaling. This expansion has the local structure underlying
mirror-protected type-II semi-Dirac criticality \cite{Huang2015}. Here, its
coefficients are determined from the fractional continuum Hamiltonian.

The full 2D dispersion, however, contains an additional softer direction
that is invisible in the coordinate-axis cuts. The two leading contributions
to $d_{z}$, namely $v_{y}p_{y}$ and $Bp_{x}^{2}$, become comparable under
the relation $p_{y}\sim p_{x}^{2}$. Thus, setting
\begin{equation}
p_{y}=qp_{x}^{2},  \label{eq_weighted_coordinate}
\end{equation}%
yields
\begin{equation}
d_{z}=(v_{y}q+B)p_{x}^{2}+O(p_{x}^{4}).  \label{eq_dz_weighted}
\end{equation}%
The condition of the cancellation of the leading quadratic contribution
selects the asymptotically soft trajectory,
\begin{equation}
p_{y}^{\star }(p_{x})=-\frac{B}{v_{y}}p_{x}^{2}+O(p_{x}^{4}),
\label{eq_soft_trajectory}
\end{equation}%
along which we obtain
\begin{equation}
d_{x}\left[ p_{x},p_{y}^{\star }(p_{x})\right] ={}C_{\mathrm{eff}%
}p_{x}^{3}+O(p_{x}^{5}),  \label{eq_dx_soft}
\end{equation}
\begin{equation}
C_{\mathrm{eff}}\equiv C-\frac{AB}{v_{y}}.  \label{eq_ceff}
\end{equation}%
Due to relation $d_{z}=O(p_{x}^{4})$ along the same trajectory, the leading
band splitting is cubic,
\begin{equation}
\Delta \left[ p_{x},p_{y}^{\star }(p_{x})\right] ={}2|C_{\mathrm{eff}%
}||p_{x}|^{3}+o(|p_{x}|^{3}).  \label{eq_cubic_soft_mode}
\end{equation}%
The asymptotically softest local direction is therefore curved rather than
aligned with any coordinate axis. We fitted $d_x$ and $d_z$ in the local two-band Hamiltonian constructed from the full Bloch states and aligned with the nodal mirror frame. The fit gives $-B/v_y=-0.26059$ and $C_{\mathrm{eff}}=-2.1532$. Across four local fitting windows, $C_{\mathrm{eff}}$
ranged from $-2.1594$ to $-2.1532$.

\begin{figure}[t]
\centering
\includegraphics[width=\columnwidth]
	{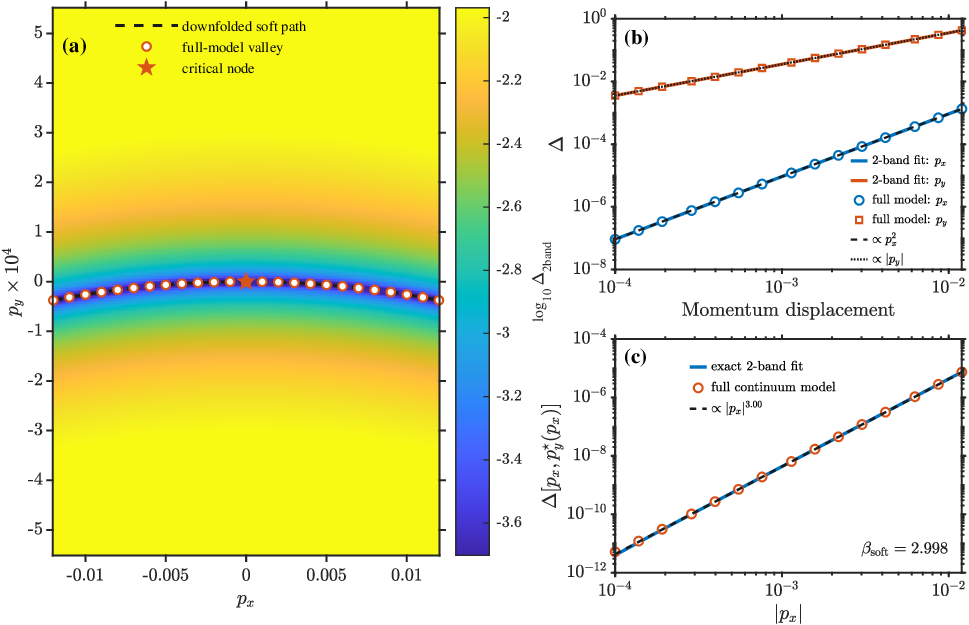}
\caption{\textbf{Higher-order critical dispersion induced by the vanishing
of the transverse velocity.} (a) The heatmap of the local two-band splitting
in the $(p_{x},p_{y})$ plane. The dashed curve is the down-bent soft
trajectory, open circles represent the minimum-gap valley produced by the
full continuum model, and the star marks the critical node. (b) Log--log
coordinate-axis cuts. Both the local two-band description and the full model
show $\Delta \propto p_{x}^{2}$ in the transverse direction, and $\Delta
\propto |p_{y}|$ in the longitudinal direction. (c) The splitting along the
curved minimum-gap valley. Both models follow the predicted cubic law.
The full-spectrum fit gives $\protect\beta_{\mathrm{soft}}=2.9985$. }
\label{eq_effective}
\end{figure}

We next test these predictions against the full continuum spectrum. Figure~%
\ref{eq_effective}(a) compares the soft trajectory predicted by the local
two-band theory with the minimum-gap valley extracted independently from the
full continuum model. Here, the full-model band splitting is defined as
\begin{equation}
\Delta_{\mathrm{full}}(p_x,p_y) = \left| E_1(\boldsymbol{k}_{\mathrm{D}}+%
\boldsymbol{p}) - E_2(\boldsymbol{k}_{\mathrm{D}}+\boldsymbol{p}) \right|,
\label{eq_full_band_splitting}
\end{equation}
where $\boldsymbol{p}$ is defined in Eq.~(\ref{eq_local_momentum_main}). The
labels $1$ and $2$ identify the two energy bands continuously tracked from
the nodal degeneracy formed by the mirror-sector branches $E_+$ and $E_-$;
they do not denote mirror eigenvalues away from the mirror-invariant line.
For each fixed $p_x$, the valley coordinate $p_y^{\mathrm{valley}}(p_x)\in%
\mathcal{N}$ is defined by
\begin{equation}
\Delta_{\mathrm{full}} \left[p_x,p_y^{\mathrm{valley}}(p_x)\right] =
\min_{p_y\in\mathcal{N}} \Delta_{\mathrm{full}}(p_x,p_y),
\label{eq_main_full_valley}
\end{equation}
where $\mathcal{N}$ is a small interval around $p_y=0$. We select the valley
branch continuously connected to the critical node. At small momenta, this
branch follows the leading parabolic form predicted by Eq.~(\ref%
{eq_soft_trajectory}). Along the same valley, the full-model splitting obeys
the relation
\begin{equation}
\begin{split}
\Delta _{\mathrm{full}}\left[ p_{x},p_{y}^{\mathrm{valley}}(p_{x})\right] &
\propto |p_{x}|^{\beta _{\mathrm{soft}}}, \\
\beta _{\mathrm{soft}}& \simeq 3.00.
\end{split}
\label{eq_main_cubic_exponent}
\end{equation}%
The agreement between the two trajectories, together with the full-model
scaling shown in Fig.~\ref{eq_effective}(c), shows that the curved cubic
channel is present in the full Bloch spectrum (not an artifact of the local
polynomial representation). Fitting the full-spectrum splitting along the minimum-gap valley over $3\times10^{-4}\leq |p_x|\leq 2\times10^{-3}$ gives $\beta_{\mathrm{soft}}=2.9985$. Across five fitting windows, the exponent ranges from $2.9975$ to $2.9994$.

Further, we define
\begin{equation}
\Delta _{\mathrm{valley}}(p_{x})={}\Delta _{\mathrm{full}}\left[
p_{x},p_{y}^{\mathrm{valley}}(p_{x})\right] .  \label{eq_valley_splitting}
\end{equation}%
The full-model splittings obey the scaling hierarchy
\begin{align}
\Delta_{\mathrm{full}}(p_x,0)&\propto |p_x|^2,  \notag \\
\Delta_{\mathrm{full}}(0,p_y)&\propto |p_y|,  \notag \\
\Delta_{\mathrm{valley}}(p_x)&\propto |p_x|^3.
\label{eq_main_three_scalings}
\end{align}%
Thus, the vanishing of the transverse velocity leads to semi-Dirac-type
dispersion along the coordinate axes: linear along the longitudinal axis and
quadratic along the transverse axis. An additional curved channel with cubic
dispersion emerges, which is not captured by the minimal semi-Dirac
Hamiltonian. As shown below, the full local mapping $\boldsymbol{p}%
\mapsto(d_z,d_x)$, including higher-order momentum terms, retains its
topological defect at this critical point.

\textit{Critical nodal topology and charge redistribution.---} For the local
map $\boldsymbol{p}\mapsto(d_z,d_x)$, the Jacobian determinant at the node
is
\begin{equation}
J= \left. \det\frac{\partial(d_z,d_x)}{\partial(p_x,p_y)} \right|_{%
\boldsymbol{p}=0}.  \label{eq:main_jacobian}
\end{equation}
For an ordinary linear DN, $J\neq0$, and its sign determines the local
orientation. At criticality, $v_x=0$ while $v_y\neq0$, rendering the
linearized map noninvertible with $J=0$. This does not imply trivial nodal
topology. The winding must instead be evaluated from the full local map,
including higher-order momentum terms.

The nodal winding number is
\begin{equation}
\nu _{\mathcal{C}}=\frac{1}{2\pi }\oint_{\mathcal{C}}d\,\arg [d_{z}(%
\boldsymbol{p})+id_{x}(\boldsymbol{p})],  \label{eq_winding}
\end{equation}%
where $\mathcal{C}$ is counterclockwise, encloses only the critical node,
and satisfies $d_{z}^{2}+d_{x}^{2}>0$ on the contour. The
orientation-preserving transformation
\begin{equation}
y^{\prime }=p_{y}+\frac{B}{v_{y}}p_{x}^{2}
\label{eq_straightened_coordinate}
\end{equation}%
gives
\begin{align}
d_{z}& =v_{y}y^{\prime }+\cdots ,  \notag \\
d_{x}& =Ap_{x}y^{\prime }+C_{\mathrm{eff}}p_{x}^{3}+\cdots .
\label{eq_critical_topological_map}
\end{align}%
For $v_{y}C_{\mathrm{eff}}\neq 0$, this map can be continuously deformed to
\begin{equation}
(d_{z},d_{x})=\left( v_{y}y^{\prime },C_{\mathrm{eff}}p_{x}^{3}\right)
\label{eq_degree_reduced_map}
\end{equation}%
without vanishing on a sufficiently small $\mathcal{C}$. Since the real
cubic is monotonic,
\begin{equation}
|\nu _{\mathcal{C}}|=1.  \label{eq_critical_winding}
\end{equation}%
The node thus remains topologically nontrivial despite its singular
linearization.

On the contour $(p_x,y')=(r\cos\theta,r^3\sin\theta)$, the norm of the reduced map is bounded below by $c r^3$ for some $c>0$ independent of $r$. The mixed term $A p_x y'$ and the omitted higher-order terms together contribute $O(r^4)$ on this contour. For sufficiently small $r$, these corrections cannot close the gap along the contour.

To compute the Berry phase from the full Bloch spectrum,
we track one nondegenerate band along a closed loop
$\mathcal C$ sampled at $M$ points. Let $|u_j\rangle$
denote the normalized cell-periodic Bloch state at the
$j$th point, with $|u_M\rangle=|u_0\rangle$.
The Berry phase is the negative argument of the cyclic
product of normalized overlaps \cite{KingSmithVanderbilt1993},
\begin{equation}
	\gamma_{\mathcal C}
	\equiv
	-\arg\!\left[
	\prod_{j=0}^{M-1}
	\frac{\langle u_j|u_{j+1}\rangle}
	{|\langle u_j|u_{j+1}\rangle|}
	\right]
	\pmod{2\pi}.
	\label{eq_discrete_berry_phase}
\end{equation}

For each of the five loops enclosing the critical node, we obtain
\begin{equation}
	\gamma_{\mathcal C}=\pi\pmod{2\pi}.
	\label{eq_critical_berry}
\end{equation}

\begin{figure}[t]
\centering
\includegraphics[width=\columnwidth]
	{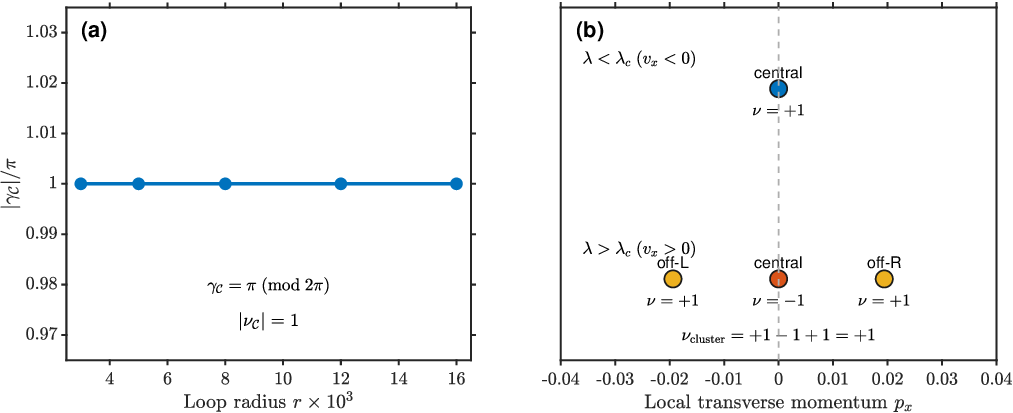}
\caption{\textbf{The critical nodal topology and charge redistribution.} (a)
The principal-branch Berry-phase magnitude $|\protect\gamma _{\mathcal{C}}|/%
\protect\pi $ remains unity for loops with radii $r=0.003$--$0.016$
enclosing the node at which the transverse velocity vanishes; the
corresponding pseudospin winding has $|\protect\nu _{\mathcal{C}}|=1$. (b)
The local one-to-three nodal bifurcation. At $\protect\lambda <\protect%
\lambda _{c}$ ($v_{x}<0$), only the persistent central mirror-protected node
occurs. At $\protect\lambda >\protect\lambda _{c}$ ($v_{x}>0$), a
symmetry-related off-mirror pair emerges and the signed windings become $%
(+1,-1,+1)$ from left to right, while $\protect\nu _{\mathrm{cluster}}=+1$
is conserved. Horizontal coordinates are the calculated transverse momenta;
the vertical separation is schematic and only distinguishes the two sides of
the transition. }
\label{eq_topology}
\end{figure}

Figure~\ref{eq_topology}(a) shows this quantization
for loop radii $r=0.003$--$0.016$, with nonzero direct
band splitting everywhere on each loop. For the real
two-band representation,
\begin{equation}
	\gamma_{\mathcal C}=\pi\nu_{\mathcal C}\pmod{2\pi}.
	\label{eq_berry_winding_main}
\end{equation}

The same near-critical normal form determines how this winding is
redistributed across the nodal bifurcation. Retaining the signed transverse
coefficient $v_{x}$, the straightened leading map yields the nodal condition
\begin{equation}
p_{x}\left( v_{x}+C_{\mathrm{eff}}p_{x}^{2}\right) =0.
\label{eq_three_node_condition}
\end{equation}%
The solution $p_{x}=0$ is the persistent central mirror-protected node. When
\begin{equation}
-v_{x}/C_{\mathrm{eff}}>0,  \label{eq_satellite_condition}
\end{equation}%
a symmetry-related satellite pair appears at the leading order,
\begin{equation}
p_{x}^{\pm }\simeq \pm \sqrt{-v_{x}/C_{\mathrm{eff}}}.
\label{eq_satellite_positions}
\end{equation}%
At each detuning, we measure momentum relative to the central mirror-protected node. For $\lambda=\lambda_c+5\times10^{-4}$, the local theory predicts $|p_x|\simeq0.019408$ for the two satellite nodes. Locating the crossings directly in the full
Bloch spectrum gives $|p_x|\simeq0.019393$ and
$p_y\simeq-9.81\times10^{-5}$ for both satellites.
For $\lambda=\lambda_c-5\times10^{-4}$, the local search
finds only the central node.
For the leading straightened map, the local Jacobians at the central and
satellite nodes are
\begin{equation*}
J_{\mathrm{c}}=-v_{y}v_{x},\qquad J_{\pm }=2v_{y}v_{x}.
\end{equation*}%
Thus the central node reverses its local orientation when $v_{x}$ changes
sign, while the two satellites have identical orientation, opposite to that
of the central node.

For the representative critical point considered here, we have $v_{y}>0$ and
$C_{\mathrm{eff}}<0$. Hence the $v_{x}<0$ side contains only the central
node with winding $+1$, whereas the satellite pair appears for $v_{x}>0$. In
the continuously oriented frame used here, the signed windings then change
as
\begin{equation}
+1\longrightarrow (+1,-1,+1).  \label{eq_charge_redistribution_main}
\end{equation}%
A loop enclosing the complete three-node cluster therefore retains
\begin{equation}
\nu _{\mathrm{cluster}}=+1,  \label{eq_cluster_winding}
\end{equation}%
equal to the winding of the single central node on the $v_{x}<0$ side.
Figure~\ref{eq_topology}(b) summarizes this one-to-three redistribution,
which preserves the total cluster winding. Winding signs depend on the frame
orientation \cite{Montambaux2018}. We use counterclockwise loops and a
continuously transported real two-band frame. Reversing its orientation
flips all signs but preserves their relative pattern and cluster-winding
conservation. For every sampled $\alpha$ along the critical line, the central-node winding in this frame was $+1$ at $\lambda=\lambda_c(\alpha)-0.02$ and $-1$ at
$\lambda=\lambda_c(\alpha)+0.02$.

The critical node thus remains topologically nontrivial despite its singular
linearization, while the bifurcation redistributes the nodal charges without
changing their sum.

\textit{Discussion and conclusion.---}
At fixed lattice geometry, we identify a critical line
$\lambda_c(\alpha)$ in the parameter plane spanned by the
fractional order $\alpha$ and the lattice anisotropy $\lambda$.
Along this line, the transverse Dirac velocity vanishes,
the longitudinal velocity remains nonzero, and the
mirror-protected central crossing persists.

Near the representative critical node, the direct band splitting is linear along the longitudinal axis, quadratic along the transverse axis, and cubic along a curved minimum-gap trajectory.
The node retains nonzero winding despite its singular
linearization, while the associated one-to-three unfolding
conserves the total winding of the local cluster. This mechanism
may be extended to other two-dimensional systems with
independently tunable dispersion and symmetry-preserving
lattice potentials.



\medskip \emph{Acknowledgments}---This work was supported by the National
Natural Science Foundation of China (Nos. 12301306 and 12471242), and by the
PIFI grant No. 2026PD0032 from the Chinese Academy of Sciences.

\medskip \emph{Data availability}--Research data or software supporting this
manuscript are not publicly available. Requests for further information or
data should be sent to the authors.


\begin{thebibliography}{99}

\bibitem{CastroNeto2009} A.~H.~Castro Neto, F.~Guinea, N.~M.~R.~Peres,
K.~S.~Novoselov, and A.~K.~Geim, The electronic properties of graphene,
Rev.~Mod.~Phys. \textbf{81}, 109 (2009).

\bibitem{Mei2012} J.~Mei, Y.~Wu, C.~T.~Chan, and Z.-Q.~Zhang,
First-principles study of Dirac and Dirac-like cones in phononic and
photonic crystals, Phys.~Rev.~B \textbf{86}, 035141 (2012).

\bibitem{Tarruell2012} L.~Tarruell, D.~Greif, T.~Uehlinger, G.~Jotzu, and
T.~Esslinger, Creating, moving and merging Dirac points with a Fermi gas in
a tunable honeycomb lattice, Nature \textbf{483}, 302 (2012).

\bibitem{Jacqmin2014} T.~Jacqmin, I.~Carusotto, I.~Sagnes, M.~Abbarchi,
D.~D.~Solnyshkov, G.~Malpuech, E.~Galopin, A.~Lema\^{\i}tre, J.~Bloch, and
A.~Amo, Direct observation of Dirac cones and a flatband in a honeycomb
lattice for polaritons, Phys.~Rev.~Lett. \textbf{112}, 116402 (2014).

\bibitem{Ozawa2019} T.~Ozawa, H.~M.~Price, A.~Amo, N.~Goldman, M.~Hafezi,
L.~Lu, M.~C.~Rechtsman, D.~Schuster, J.~Simon, O.~Zilberberg, and
I.~Carusotto, Topological photonics, Rev.~Mod.~Phys. \textbf{91}, 015006
(2019).

\bibitem{Li2020} J.~Li, L.~Wang, J.~Liu, R.~Li, Z.~Zhang, and X.-Q.~Chen,
Topological phonons in graphene, Phys.~Rev.~B \textbf{101}, 081403(R) (2020).

\bibitem{Zak1989} J.~Zak, Berry's phase for energy bands in solids,
Phys.~Rev.~Lett. \textbf{62}, 2747 (1989).

\bibitem{Dietl2008} P.~Dietl, F.~Pi\'echon, and G.~Montambaux, New magnetic
field dependence of Landau levels in a graphenelike structure,
Phys.~Rev.~Lett. \textbf{100}, 236405 (2008).

\bibitem{PardoPickett2009} V.~Pardo and W.~E.~Pickett, Half-metallic
semi-Dirac-point generated by quantum confinement in $\mathrm{TiO}_2/\mathrm{%
VO}_2$ nanostructures, Phys.~Rev.~Lett. \textbf{102}, 166803 (2009).

\bibitem{Banerjee2009} S.~Banerjee, R.~R.~P.~Singh, V.~Pardo, and
W.~E.~Pickett, Tight-binding modeling and low-energy behavior of the
semi-Dirac point, Phys.~Rev.~Lett. \textbf{103}, 016402 (2009).

\bibitem{Montambaux2009} G.~Montambaux, F.~Pi\'echon, J.-N.~Fuchs, and
M.~O.~Goerbig, Merging of Dirac points in a two-dimensional crystal,
Phys.~Rev.~B \textbf{80}, 153412 (2009).

\bibitem{Delplace2010} P.~Delplace and G.~Montambaux, Semi-Dirac point in
the Hofstadter spectrum, Phys.~Rev.~B \textbf{82}, 035438 (2010).

\bibitem{Real2020} B.~Real, O.~Jamadi, M.~Mili\'{c}evi\'{c}, N.~Pernet,
P.~St-Jean, T.~Ozawa, G.~Montambaux, I.~Sagnes, A.~Lema\^{\i}tre, L.~Le
Gratiet, A.~Harouri, S.~Ravets, J.~Bloch, and A.~Amo, Semi-Dirac transport
and anisotropic localization in polariton honeycomb lattices,
Phys.~Rev.~Lett. \textbf{125}, 186601 (2020).

\bibitem{Huang2015} H.~Huang, Z.~Liu, H.~Zhang, W.~Duan, and D.~Vanderbilt,
Emergence of a Chern-insulating state from a semi-Dirac dispersion,
Phys.~Rev.~B \textbf{92}, 161115(R) (2015).

\bibitem{Park2008Anisotropic} C.-H.~Park, L.~Yang, Y.-W.~Son, M.~L.~Cohen,
and S.~G.~Louie, Anisotropic behaviours of massless Dirac fermions in
graphene under periodic potentials, Nat.~Phys. \textbf{4}, 213 (2008).

\bibitem{BreyFertig2009} L.~Brey and H.~A.~Fertig, Emerging zero modes for
graphene in a periodic potential, Phys.~Rev.~Lett. \textbf{103}, 046809
(2009).

\bibitem{Chou2020} Y.-Z.~Chou, Y.~Fu, J.~H.~Wilson, E.~J.~K\"onig, and
J.~H.~Pixley, Magic-angle semimetals with chiral symmetry, Phys.~Rev.~B
\textbf{101}, 235121 (2020).

\bibitem{Sheffer2023} Y.~Sheffer, R.~Queiroz, and A.~Stern, Symmetries as
the guiding principle for flattening bands of Dirac fermions, Phys.~Rev.~X
\textbf{13}, 021012 (2023).

\bibitem{Laskin1} N.~Laskin, Fractional quantum mechanics and L\'evy path
integrals, Phys.~Lett.~A \textbf{268}, 298 (2000).

\bibitem{Laskin2002} N.~Laskin, Fractional Schr\"odinger equation,
Phys.~Rev.~E \textbf{66}, 056108 (2002).

\bibitem{Laskin-book} N.~Laskin, \textit{Fractional Quantum Mechanics}
(World Scientific, Singapore, 2018).

\bibitem{FeffermanWeinstein2012} C.~L.~Fefferman and M.~I.~Weinstein,
Honeycomb lattice potentials and Dirac points, J.~Am.~Math.~Soc. \textbf{25}%
, 1169 (2012).

\bibitem{XieZhu2021} P.~Xie and Y.~Zhu, Wave packets in the fractional
nonlinear Schr\"odinger equation with a honeycomb potential, Multiscale
Model.~Simul. \textbf{19}, 951 (2021).

\bibitem{Guyette2026} B.~R.~Guyette, J.~M.~Lewis, and L.~D.~Carr, Tunable
bands in one-dimensional fractional quantum media, Phys.~Rev.~E \textbf{114}%
, 014106 (2026).

\bibitem{Longhi2015} S.~Longhi, Fractional Schr\"odinger equation in optics,
Opt.~Lett. \textbf{40}, 1117 (2015).

\bibitem{Shilong} S. Liu, Y. Zhang, B. A. Malomed, and E. Karimi,
Experimental realisations of the fractional Schr\"{o}dinger equation in the
temporal domain, Nat.~Commun. \textbf{14}, 222 (2023).

\bibitem{Liu2025Emulator}
S.~Liu, Y.~Zhang, S.~Virally, E.~Karimi,
B.~A.~Malomed, and D.~V.~Seletskiy,
Experimental emulator of pulse dynamics in
fractional nonlinear Schr\"odinger equation,
Laser Photonics Rev. \textbf{19}, 2401714 (2025).

\bibitem{Wu2020} W.~Wu, Z.-M.~Yu, X.~Zhou, Y.~X.~Zhao, and S.~A.~Yang,
Higher-order Dirac fermions in three dimensions, Phys.~Rev.~B \textbf{101},
205134 (2020).

\bibitem{deGail2012} R.~de Gail, M.~O.~Goerbig, and G.~Montambaux, Magnetic
spectrum of trigonally warped bilayer graphene: Semiclassical analysis,
zero modes, and topological winding numbers, Phys.~Rev.~B \textbf{86},
045407 (2012).

\bibitem{Mohan2021} P.~Mohan, U.~Ghorai, and R.~Sensarma, Trigonal warping,
satellite Dirac points, and multiple field tuned topological transitions in
twisted double bilayer graphene, Phys.~Rev.~B \textbf{103}, 155149 (2021).


\bibitem{Chaos-review} B.~A.~Malomed, Basic fractional nonlinear-wave models
and solitons, Chaos \textbf{34}, 022102 (2024).

\bibitem{volume} P.~G.~Kevrekidis and J.~Cuevas-Maraver, eds., \textit{%
Fractional Dispersive Models and Applications: Recent Developments and
Future Perspectives}, Nonlinear Systems and Complexity, Vol.~37 (Springer,
Cham, 2024).

\bibitem{Abatangelo2021}
N.~Abatangelo,
Higher-order fractional Laplacians: An overview,
Bruno Pini Math. Anal. Semin.
\textbf{12}, 53 (2021).

\bibitem{Staliunas} K. Staliunas and R. Herrero, Nondiffractive propagation
of light in photonic crystals, Phys. Rev. E \textbf{73}, 016601 (2006).

\bibitem{Staliunas 2} K. Staliunas, R. Herrero, and G. J. de Valc\'{a}rcel,
Subdiffractive band-edge solitons in Bose-Einstein condensates in periodic
potentials, Phys. Rev. E \textbf{73}, 065603(R)\ (2006).

\bibitem{de Sterke} A. Blanco-Redondo, C. Martijn de Sterke, J. E. Sipe, T.
F. Krauss, B. J. Eggleton, and C. Husko, Pure-quartic solitons, Nat.~Commun.
\textbf{7}, 10427 (2016).

\bibitem{de Sterke 2} A. F. J. Runge, D. D. Hudson, K. K. K. Tam, C. Martijn
de Sterke, and A. Blanco-Redondo, The pure-quartic soliton laser, Nat.~Photonics \textbf{14}, 492 (2020).

\bibitem{de Sterke 3} C. M. de Sterke, A. F. J. Runge, D. D. Hudson, and A.
Blanco-Redondo, Pure-quartic solitons and their generalizations---Theory and
experiments, APL Photonics \textbf{6}, 091101 (2021).

\bibitem{review}
Y.~Zhang, W.~Feng, Q.~Wang, X.~Ren, X.~Zhang, D.~Zou, and X.~Li,
Optical solitons dominated by pure-high-even-order dispersion: Research progress of pure-quartic solitons,
Laser Photonics Rev. \textbf{20}, e71177 (2026).

\bibitem{Riesz} M.~Cai and C.~Li, On Riesz derivative,
Fract.~Calc.~Appl.~Anal. \textbf{22}, 287 (2019).

\bibitem{Park2008Collimation}
C.-H.~Park, Y.-W.~Son, L.~Yang, M.~L.~Cohen,
and S.~G.~Louie,
Electron beam supercollimation in graphene superlattices,
Nano Lett. \textbf{8}, 2920 (2008).

\bibitem{Bistritzer2011}
R.~Bistritzer and A.~H.~MacDonald,
Moir\'e bands in twisted double-layer graphene,
Proc. Natl. Acad. Sci. USA  \textbf{108},
12233 (2011).

\bibitem{KingSmithVanderbilt1993} R.~D.~King-Smith and D.~Vanderbilt, Theory
of polarization of crystalline solids, Phys.~Rev.~B \textbf{47}, 1651(R)
(1993).

\bibitem{Montambaux2018} G.~Montambaux, L.-K.~Lim, J.-N.~Fuchs, and
F.~Pi\'echon, Winding vector: How to annihilate two Dirac points with the
same charge, Phys.~Rev.~Lett. \textbf{121}, 256402 (2018).
\end{thebibliography}
\end{document}